\documentclass[aps,prd,preprint,12pt,titlepage,eqsecnum,nofootinbib,amsmath,amssymb,floatfix]{revtex4-2}
\usepackage[T1]{fontenc}
\usepackage[utf8]{inputenc}
\usepackage{lmodern}
\usepackage{microtype}
\usepackage{etoolbox}
\usepackage{graphicx}
\usepackage{booktabs}
\usepackage{bm}
\usepackage{xcolor}
\usepackage[compat=1.1.0]{tikz-feynman}
\tikzfeynmanset{warn luatex=false,medium/.style={/tikz/node distance=1.5cm}}
\definecolor{diagramInk}{HTML}{30343B}
\definecolor{diagramALP}{HTML}{000000}
\usepackage[colorlinks=true,linkcolor=blue!60!black,citecolor=blue!60!black,urlcolor=blue!60!black]{hyperref}
\graphicspath{{figures/}}

\newcommand{\ProfiledBoundaryMassMeV}{1.016}

\newcommand{\philic}{\mathrm{philic}}
\newcommand{\phobic}{\mathrm{phobic}}
\newcommand{\SM}{\mathrm{SM}}
\newcommand{\pout}{P_{\mathrm{out}}}
\newcommand{\ptmiss}{p_T^{\mathrm{miss}}}
\newcommand{\Lumi}{\mathcal L_{\mathrm{int}}}
\newcommand{\GeV}{\,\mathrm{GeV}}
\newcommand{\TeV}{\,\mathrm{TeV}}
\newcommand{\dd}{\mathrm d}

\newcommand{\fusion}[3]{%
\begin{tikzpicture}[x=.95cm,y=.95cm,line width=.7pt,
draw=diagramInk,every node/.style={font=\small,text=diagramInk}]
\begin{feynman}
\vertex (emIn) at (-2,1.05);
\vertex [dot] (vTop) at (-.55,1.05) {};
\vertex (emOut) at (2,1.05);
\vertex (epIn) at (-2,-1.05);
\vertex [dot] (vBottom) at (-.55,-1.05) {};
\vertex (epOut) at (2,-1.05);
\vertex [dot] (fusionVertex) at (.35,0) {};
\vertex (alpOut) at (2,0);
\diagram* {
(emIn) -- [fermion] (vTop) -- [fermion] (emOut),
(epIn) -- [anti fermion] (vBottom) -- [anti fermion] (epOut),
(vTop) -- [photon,edge label={$#1$}] (fusionVertex),
(vBottom) -- [photon,edge label'={$#2$}] (fusionVertex),
(fusionVertex) -- [scalar,color=diagramALP] (alpOut),
};
\node[above] at (emIn) {$e^-$};
\node[above] at (emOut) {$e^-$};
\node[below] at (epIn) {$e^+$};
\node[below] at (epOut) {$e^+$};
\node[right,text=diagramALP] at (alpOut) {$a$};
\node at (0,-1.65) {#3};
\end{feynman}
\end{tikzpicture}}

\hypersetup{
pdftitle={Discriminating photophobic axion-like particles through electron kinematics at FCC-ee},
pdfauthor={Yu-Peng Jiao, Shi-Yu Wang, Hong-Hao Zhang, Giacomo Cacciapaglia}}
\AtBeginEnvironment{thebibliography}{\interlinepenalty=10000}

\begin{document}
\raggedbottom
\clubpenalty=10000
\widowpenalty=10000
\displaywidowpenalty=10000
\title{Discriminating photophobic axion-like particles through electron kinematics at FCC-ee}
\author{Yu-Peng Jiao$^{a}$}
\author{Shi-Yu Wang$^{a}$}
\author{Hong-Hao Zhang$^{a}$}\email[Corresponding author. ]{zhh98@mail.sysu.edu.cn}
\author{Giacomo Cacciapaglia$^{b}$}\email[Corresponding author. ]{cacciapa@lpthe.jussieu.fr}
\affiliation{$^a$School of Physics, Sun Yat-Sen University, Guangzhou 510275, China}
\affiliation{$^b$Laboratoire de Physique Th\'eorique et Hautes \'Energies (LPTHE), UMR 7589,
Sorbonne Universit\'e \& CNRS, 4 place Jussieu, 75252 Paris Cedex 05, France}

\begin{abstract}
An axion-like particle that escapes the detector can carry information about its electroweak interactions through the visible particles produced in association with it. We investigate this possibility in $e^+e^-\to e^+e^-a$ at the Future Circular electron-positron Collider with $\sqrt{s}=240\GeV$ by testing the photophobic benchmark ($C_{BB}=-C_{WW}$) against the photophilic reference ($C_{BB}=C_{WW}$). Although both share the same pseudoscalar Lorentz structure, the absence of tree-level two-photon fusion in the photophobic case alters the angular and transverse-momentum distributions of the accompanying electrons. A three-class multivariate analysis combines these observables, following physics preselection cuts against $e^+e^-\gamma$, $Z$-pole, $W^+W^-$, high-recoil $\nu\bar\nu$, and $\tau^+\tau^-$ backgrounds, to isolate the photophobic signal from photophilic ALP and Standard Model backgrounds. With the ALP samples normalized to equal production rates, the conditional area under the receiver operating characteristic curve between the two ALP classes reaches $0.722$. For a photophobic signal and an integrated luminosity of $10.8\,\mathrm{ab}^{-1}$, the binned likelihood-ratio test yields a median expected exclusion of the photophilic hypothesis at the $95\%$ confidence level up to a sampled mass of $m_a\simeq0.361\GeV$, probing photophobic couplings down to $\Lambda_P^{-1}\simeq 1.48\times10^{-4}\,\mathrm{GeV}^{-1}$ at $m_a\simeq 1\,\mathrm{MeV}$. The accompanying electron kinematics thus provide a direct probe of the ALP electroweak coupling structure even when the ALP decays invisibly.
\end{abstract}
\maketitle

\tableofcontents
\newpage

\section{Introduction}
\label{sec:introduction}

Axion-like particles (ALPs) arise in many extensions of the Standard Model (SM) as pseudo-Nambu--Goldstone bosons of spontaneously broken approximate global symmetries. Unlike the quantum chromodynamics (QCD) axion, an ALP can have a mass independent of its symmetry-breaking scale, so its collider phenomenology depends on the relative strengths of its couplings to SM fields. In particular, couplings to electroweak gauge bosons open several production and decay channels through which specific operator combinations can be tested~\cite{Bauer:2017,Brivio:2017}.

The photophobic ALP provides a well-motivated example of such coupling alignment~\cite{Craig:2018}. In this class of scenarios, a cancellation between the coefficients $C_{WW}$ and $C_{BB}$ of the electroweak gauge-boson operators suppresses the tree-level coupling to two photons while preserving interactions with $Z\gamma$, $ZZ$, and $W^+W^-$, thereby relaxing the stringent astrophysical and diphoton constraints that ordinarily dominate ALP phenomenology. Recent collider studies have explored heavy photophobic ALPs through $Z\gamma$, $W^+W^-$, and vector-boson-associated final states at the LHC, HL-LHC, and future $100\,\mathrm{TeV}$ proton colliders~\cite{Aiko:2024,Ding:2024,Ding:2025ww,Ding:2025hh}, while light long-lived photophobic ALPs have been investigated via displaced decays at both the HL-LHC and future lepton colliders~\cite{Yue:2025,Yue:2026}. Inspired by composite Higgs models~\cite{Cacciapaglia:2021agf,Cacciapaglia:2020kgq}, we consider a scenario where leading-order couplings to fermions are also vanishing~\cite{Craig:2018}. In such frameworks, the electroweak couplings of a light singlet pseudo-Nambu--Goldstone boson are determined by the Wess--Zumino--Witten anomaly of the underlying global symmetry-breaking pattern: photophobic alignment ($C_{BB}=-C_{WW}$) naturally arises in cosets such as $SU(4)/Sp(4)$~\cite{Arbey:2015exa}, $SU(4)^2/SU(4)$~\cite{Ma:2015gra}, and $SU(6)/Sp(6)$~\cite{Cai:2018tet,Cai:2019cow,Cai:2020bhd}, whereas photophilic alignment ($C_{BB}=C_{WW}$) emerges in $SU(5)/SO(5)$~\cite{Agugliaro:2018vsu}. Although radiative corrections regenerate photon and fermion couplings so that the particle is not strictly stable~\cite{Craig:2018}, for ALPs lighter than the $Z$ boson the resulting lifetime can be long enough for such a light ALP to escape a collider detector before decaying. In that regime, the ALP cannot be reconstructed from its decay products, and sensitivity relies entirely on the kinematics of the accompanying visible particles and missing momentum.

At hadron colliders, such states have been probed extensively via mono-photon, mono-jet, mono-$V$ ($V=W,Z$), and associated jet-photon or top-quark channels with large missing transverse energy~\cite{Mimasu:2014nea,Brivio:2017,Ebadi:2019}. At electron--positron facilities, $B$-factory monophoton searches constrain MeV--GeV invisible ALPs~\cite{Dolan:2017}, while future high-luminosity lepton colliders such as FCC-ee and CEPC are projected to substantially extend the reach through monophoton, mono-$V$, and leptonic $Z$-decay ($Z\to\ell^+\ell^-a$) signatures~\cite{Bauer:2018uxu,Calibbi:2022,Polesello:2025,Bao:2025}. Although these inclusive missing-energy searches provide powerful discovery and exclusion reach, signatures featuring only a single recoiling visible object offer limited handles to disentangle the underlying electroweak coupling structure once a signal is observed.

Future electron--positron colliders offer a clean environment and high luminosity for probing these electroweak interactions~\cite{FCC:2025FS}. Previous studies have investigated visible diphoton decays of ALPs produced via vector-boson fusion (VBF), including $W^+W^-$ fusion at CLIC~\cite{Yue:2022} and $\gamma\gamma$ fusion at FCC-ee and the ILC~\cite{RebelloTeles:2024}. In our earlier work~\cite{Wang:2025}, we examined photophobic ALPs in $Z\to\gamma a$ at the $Z$ pole, combining prompt and displaced leptonic decays with the complementary monophoton signature from detector-escaping ALPs. Related studies have used outgoing electron azimuthal correlations in $e^+e^-\to e^+e^-a\to e^+e^-\gamma\gamma$ to test the charge-conjugation and parity (CP) structure of the ALP--photon vertex~\cite{Ding:2026}, as well as charged-lepton angular distributions in associated production to distinguish vector from pseudoscalar interactions~\cite{Xing:2026}.

In this work, we address a complementary question: whether two ALP benchmarks that share the exact same pseudoscalar Lorentz structure but differ in their electroweak Wilson coefficients can be discriminated when the ALP escapes the detector. Focusing on neutral VBF production, $e^+e^-\to e^+e^-a$, at the Future Circular electron-positron Collider (FCC-ee) with $\sqrt{s}=240\GeV$, we consider a model with $C_{BB}=-C_{WW}$ as the photophobic signal and $C_{BB}=C_{WW}$ as the photophilic background benchmark~\cite{Cacciapaglia:2021agf}, alongside the irreducible SM background $e^+e^-\to e^+e^-\nu\bar\nu$ as well as the reducible $e^+e^-\to e^+e^-\gamma$ and $e^+e^-\to\tau^+\tau^-$ backgrounds controlled by physics preselection.

The kinematic distinction originates directly from the tree-level production amplitudes. In the photophilic benchmark, $\gamma\gamma$ fusion enhances collinear emission along both incoming beam lines. This diagram vanishes at the leading order in the photophobic benchmark, where every contributing neutral-fusion diagram contains at least one massive $Z$ propagator. The resulting shift in electron scattering angles and transverse recoil enables a kinematic separation of the photophobic signal. We first analyze the normalized kinematic distributions and optimize a multivariate classifier at equal ALP production rates, before folding in the physical cross sections and lifetime-dependent escape probabilities across the $(m_a,\Lambda^{-1}_P)$ plane. With $\Lumi=10.8\,\mathrm{ab}^{-1}$ at $\sqrt{s}=240\GeV$, a likelihood test on the classifier output yields a median expected exclusion of the photophilic benchmark at nominal $95\%$ CL up to $m_a\simeq0.361\GeV$, reaching $\Lambda^{-1}_P\simeq1.48\times10^{-4}\GeV^{-1}$ near $m_a\simeq 1\,\mathrm{MeV}$.

The paper is organized as follows. Section~\ref{sec:model} defines the effective electroweak interactions and the two ALP benchmarks. Section~\ref{sec:collider} presents the collider analysis, covering the production kinematics, reconstructed electron observables, multivariate classification, and lifetime-dependent sensitivity at FCC-ee. Section~\ref{sec:summary} summarizes our conclusions.

\section{Theoretical framework}
\label{sec:model}

\subsection{Electroweak ALP interactions}

We consider an effective Lagrangian describing the interactions of the ALP $a$ with the $SU(2)_L\times U(1)_Y$ gauge fields,
\begin{align}
\mathcal L\supset{}
\frac12(\partial_\mu a)^2-\frac12m_a^2a^2
+\frac{a}{\Lambda}\left[
g^2C_{WW}W^i_{\mu\nu}\widetilde W^{i\mu\nu}
+g'^2C_{BB}B_{\mu\nu}\widetilde B^{\mu\nu}
\right],
\label{eq:gauge}
\end{align}
where $\Lambda$ is the effective interaction scale, $C_{WW}$ and $C_{BB}$ are dimensionless Wilson coefficients, $g$ and $g'$ denote the electroweak gauge couplings, and $\widetilde V^{\mu\nu}=\epsilon^{\mu\nu\rho\sigma}V_{\rho\sigma}/2$. We treat $m_a$ and $\Lambda$ as independent parameters.

After electroweak symmetry breaking, the neutral-boson interactions take the form
\begin{align}
\mathcal L_{aVV}=\frac{e^2a}{\Lambda}\bigg[
C_{\gamma\gamma}F_{\mu\nu}\widetilde F^{\mu\nu}
+\frac{2C_{\gamma Z}}{s_Wc_W}F_{\mu\nu}\widetilde Z^{\mu\nu}
+\frac{C_{ZZ}}{s_W^2c_W^2}Z_{\mu\nu}\widetilde Z^{\mu\nu}
\bigg],
\label{eq:neutral}
\end{align}
with $s_W=\sin\theta_W$, $c_W=\cos\theta_W$, and the mass-eigenstate coefficients
\begin{align}
C_{\gamma\gamma}&=C_{WW}+C_{BB},\nonumber\\
C_{\gamma Z}&=c_W^2C_{WW}-s_W^2C_{BB},\nonumber\\
C_{ZZ}&=c_W^4C_{WW}+s_W^4C_{BB}.
\label{eq:relations}
\end{align}
With the gauge couplings factored out as in Eq.~\eqref{eq:gauge}, the tree-level photophobic condition $C_{\gamma\gamma}=0$ corresponds simply to $C_{BB}=-C_{WW}$.

\subsection{Photophobic signal and photophilic background}

We define the photophobic signal benchmark by $(C_{WW},C_{BB})=(1,-1)$ and the photophilic background benchmark by $(1,1)$, with their neutral-current couplings listed in Table~\ref{tab:benchmarks}. While the photophobic benchmark has $C_{\gamma\gamma}=0$ and nonvanishing $C_{\gamma Z}$ and $C_{ZZ}$, the photophilic benchmark retains a tree-level diphoton coupling. Because both benchmarks share the interaction structure $aV_{\mu\nu}\widetilde V^{\mu\nu}$, comparing them directly tests sensitivity to the electroweak coefficient combination within a fixed Lorentz structure.

\begin{table}[tbp]
\caption{Neutral electroweak coupling coefficients for the two ALP benchmarks in the normalization of Eq.~\eqref{eq:gauge}.}
\label{tab:benchmarks}
\begin{ruledtabular}
\begin{tabular}{lcc}
&\shortstack{Photophobic\\signal}&\shortstack{Photophilic\\background}\\ \hline
$(C_{WW},C_{BB})$&$(1,-1)$&$(1,1)$\\
$C_{\gamma\gamma}$&$0$&$2$\\
$C_{\gamma Z}$&$1$&$c_W^2-s_W^2$\\
$C_{ZZ}$&$c_W^4-s_W^4$&$c_W^4+s_W^4$
\end{tabular}
\end{ruledtabular}
\end{table}

We set direct tree-level ALP--fermion couplings to zero, while retaining radiatively induced loop couplings in the decay width evaluation. In the sensitivity scan, the photophobic signal and photophilic background are evaluated using their respective physical cross sections and total widths across the $(m_a,\Lambda^{-1})$ plane.

\section{Collider signatures at FCC-ee}
\label{sec:collider}

\subsection{Neutral fusion and the missing two-photon enhancement}
\label{sec:production}

\begin{figure}[tbp]
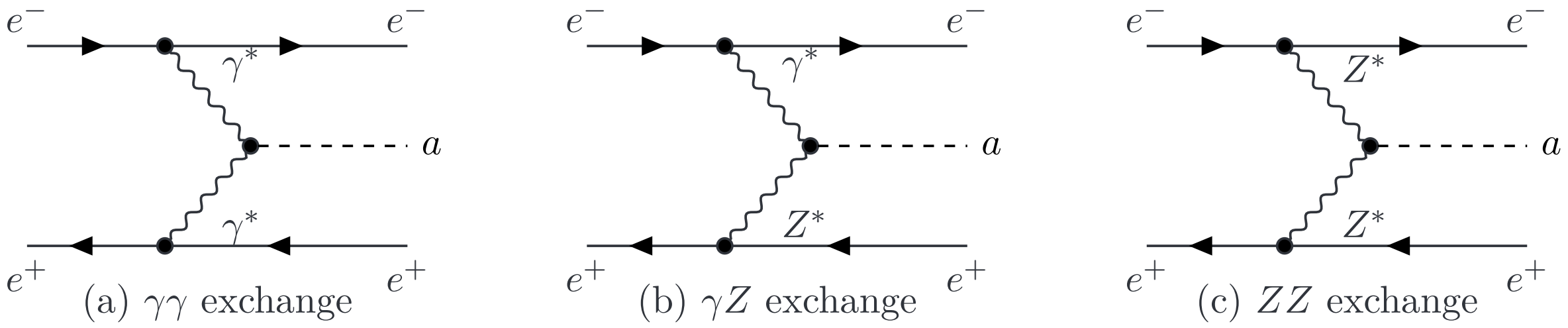

\centering
\begin{minipage}[t]{.32\textwidth}\centering
\fusion{\gamma^*}{\gamma^*}{(a) $\gamma\gamma$ exchange}
\end{minipage}\hfill
\begin{minipage}[t]{.32\textwidth}\centering
\fusion{\gamma^*}{Z^*}{(b) $\gamma Z$ exchange}
\end{minipage}\hfill
\begin{minipage}[t]{.32\textwidth}\centering
\fusion{Z^*}{Z^*}{(c) $ZZ$ exchange}
\end{minipage}
\caption{Neutral-fusion diagrams for $e^+e^-\to e^+e^-a$. Diagram (a) vanishes at tree level in the photophobic benchmark but dominates low-$Q^2$ scattering in the photophilic benchmark. Diagram (b) implicitly includes the $Z^*\gamma^*$ permutation.}
\label{fig:diagrams}
\end{figure}

We study neutral vector-boson fusion,
\begin{equation}
e^-(p_1)e^+(p_2)\to e^-(p_3)e^+(p_4)a(k),
\label{eq:process}
\end{equation}
where the ALP escapes the detector unseen. Figure~\ref{fig:diagrams} illustrates the contributing neutral-fusion topologies. For the photophobic benchmark, the tree-level production amplitude is the coherent sum
\begin{equation}
\mathcal M_\phobic=
\mathcal M_{\gamma Z}+\mathcal M_{Z\gamma}+\mathcal M_{ZZ},
\qquad \mathcal M_{\gamma\gamma}=0,
\label{eq:amplitude}
\end{equation}
whereas the photophilic benchmark additionally includes $\mathcal M_{\gamma\gamma}$. All nonvanishing diagrams and their interference are retained in each case.

The propagator structure governs the behavior of the amplitude at small momentum transfer. Defining $q_1=p_1-p_3$, $q_2=p_2-p_4$, and $Q_i^2=-q_i^2>0$, the scalar parts of the propagators scale as
\begin{equation}
D_\gamma\sim-\frac{1}{Q_i^2},
\qquad
D_Z\sim-\frac{1}{Q_i^2+m_Z^2}.
\label{eq:propagators}
\end{equation}
Virtual photon exchange produces the familiar collinear logarithmic enhancement $\dd n_\gamma\propto\dd Q^2/Q^2$~\cite{Frixione:1993EPA}, whereas the massive $Z$ propagator saturates to $-1/m_Z^2$ for $Q_i^2\ll m_Z^2$. Consequently, $\gamma\gamma$ fusion strongly favors double forward scattering in which both outgoing electrons remain nearly collinear with the beams, whereas $\gamma Z$ fusion supports a collinear enhancement along at most one beam line.

For an ultra-relativistic outgoing electron carrying energy $E'=(1-x)E_{\rm beam}\gg m_e$ (where $x$ is the energy fraction transferred to the exchanged boson) and deflected through a small scattering angle $\theta_{\rm sc}\ll 1$ relative to its incoming beam, the transverse momentum and pseudorapidity $\eta=-\ln\tan(\theta/2)$ satisfy $p_T\simeq E'\theta_{\rm sc}$ and $\theta_{\rm sc}\simeq2e^{-|\eta|}$ along either beam line, where the polar angle $\theta$ is measured relative to the incoming $e^-$ direction ($\theta=\theta_{\rm sc}$ for $e^-$ and $\theta=\pi-\theta_{\rm sc}$ for $e^+$). The virtuality $Q^2$ is then related to $p_T$ and $|\eta|$ by
\begin{align}
Q^2&\simeq\frac{p_T^2+x^2m_e^2}{1-x}
\simeq Q_{\min}^2+(1-x)E_{\rm beam}^2\theta_{\rm sc}^2,\nonumber\\
Q^2-Q_{\min}^2&\simeq
4(1-x)E_{\rm beam}^2e^{-2|\eta|},
\label{eq:kinematic-link}
\end{align}
where $Q_{\min}^2=x^2m_e^2/(1-x)$. For $Q^2\gg Q_{\min}^2$, the equivalent-photon phase-space measure $\dd Q^2/Q^2\simeq2\,\dd\theta_{\rm sc}/\theta_{\rm sc}$ integrates to the collinear logarithm $\ln(Q_{\max}^2/Q_{\min}^2)$, mapping small momentum transfer $Q^2$ directly onto large $|\eta|$ and small $p_T$.

This collinear enhancement translates directly into distinct final-state electron kinematics. In the photophilic benchmark ($\mathcal M_{\gamma\gamma}\neq 0$), simultaneous virtual-photon exchange along both fermion lines populates the doubly collinear phase space, pushing both scattered electrons toward large pseudorapidity $|\eta|$ near the forward acceptance boundary and softer transverse momentum $p_T$. Removing the tree-level $\gamma\gamma$ channel in the photophobic benchmark ($\mathcal M_{\gamma\gamma}=0$) therefore depletes the doubly collinear region and shifts the phase-space weight toward events with at least one centrally scattered, higher-$p_T$ electron, producing a more central pseudorapidity distribution and harder transverse-momentum spectra. Although detector acceptance cuts truncate the extreme forward region, these production-level differences persist after reconstruction, enabling the two benchmarks to be discriminated directly through their outgoing-electron pseudorapidity and transverse-momentum distributions.

\subsection{Reconstructed electron distributions and preselection}
\label{sec:kinematics}

We simulate $e^+e^-$ collisions at $\sqrt{s}=240\GeV$ using the Innovative Detector for Electron--positron Accelerator (IDEA) parameterization~\cite{FCC:2025FS}. Parton-level events are generated with \textsc{MadGraph5\_aMC@NLO}, interfaced with \textsc{Pythia8} for showering and \textsc{Delphes} for fast detector simulation~\cite{MadGraph,Pythia,Delphes}. Events are required to contain two reconstructed opposite-sign electrons satisfying the baseline cut,
\begin{align}
p_T(e^\pm)>2.5\GeV,\qquad |\eta(e^\pm)|<2.5,\qquad \Delta R_{ee}>0.4,\qquad N_\gamma=0.
\label{eq:cuts}
\end{align}
Reconstructed electrons are ordered by transverse momentum ($p_{T1}\geq p_{T2}$), with energies $E_i$ and pseudorapidities $\eta_i$ defined relative to the incoming $e^-$ beam axis ($+z$). The missing transverse momentum is denoted by $\ptmiss$. For the SM background, we include three SM processes at $\sqrt{s}=240\GeV$: (i) $e^+e^-\to e^+e^-\nu_\ell\bar\nu_\ell$; (ii) $e^+e^-\to e^+e^-\gamma$; (iii) $e^+e^-\to\tau^+\tau^-$.

To suppress these large SM backgrounds prior to multivariate classification, we impose the sequential physics preselection cuts

\begin{equation}
\begin{gathered}
\ptmiss > 10\GeV, \quad |\cos\theta_{\rm miss}| < 0.98, \quad -20\GeV < m_{\rm recoil} < 15\GeV, \\
|m_{ee}-m_Z| > 10\GeV, \quad m_{ee} \notin (150, 200)\GeV.
\end{gathered}
\label{eq:preselection}
\end{equation}

where $m_{ee}$ is the dielectron invariant mass, $m_Z=91.1876\GeV$, $\cos\theta_{\rm miss}=-p_{z,ee}/|\bm p_{ee}|$, and $m_{\rm recoil}=\operatorname{sgn}(m_{\rm recoil}^2)\sqrt{|m_{\rm recoil}^2|}$ with $m_{\rm recoil}^2=(\sqrt{s}-E_{ee})^2-|\bm p_{ee}|^2$. Requiring $\ptmiss>10\GeV$ and $|\cos\theta_{\rm miss}|<0.98$ removes beam-collinear lost-photon $e^+e^-\gamma$ events completely. The $m_{ee}$ cuts veto both the on-shell $Z\to e^+e^-$ resonance and the $W^+W^-\to e^+\nu e^-\bar\nu$ threshold peak above $2m_W$ ($150<m_{ee}<200\GeV$) while preserving the extreme forward photophilic tail at $m_{ee}>200\GeV$. Finally, restricting the recoil mass to $-20\GeV<m_{\rm recoil}<15\GeV$ removes $Z\to\nu\bar\nu$, the high-recoil $\nu\bar\nu$ continuum including the steeply rising $15\text{--}20\GeV$ SM edge, and suppresses $\tau^+\tau^-$ to $0.011\%$, leaving $1.613\,\mathrm{fb}$ of SM $e^+e^-\nu\bar\nu$ events.

\begin{table}[tbp]
\caption{Preselection cut flow at $10\GeV$ ALP mass and the SM backgrounds at $\sqrt{s}=240\GeV$.}
\label{tab:cutflow}
\scriptsize
\begin{ruledtabular}
\begin{tabular}{lccccc}
Process &
\shortstack{Baseline} &
\shortstack{$p_T^{\rm miss}>10\GeV$} &
\shortstack{$|\cos\theta_{\rm miss}|<0.98$} &
\shortstack{$Z+WW$ veto} &
\shortstack{$-20<m_{\rm rec}<15\GeV$} \\ \hline
Photophobic & $78.57\%$ & $78.23\%$ & $77.22\%$ & $49.77\%$ & $38.26\%$ \\
Photophilic& $79.21\%$ & $78.57\%$ & $77.07\%$ & $40.21\%$ & $30.03\%$ \\
SM $e^+e^-\to e^+e^-\nu\bar\nu$ & $89.08\%$ & $81.81\%$ & $79.80\%$ & $42.45\%$ &$0.619\%$ \\
SM $e^+e^-\to e^+e^-\gamma$ & $46.64\%$ & $0.013\%$ & $0\%$ & $0\%$ & $0\%$ \\
SM $e^+e^-\to\tau^+\tau^-$ & $73.27\%$ & $52.49\%$ & $52.46\%$ & $41.35\%$ & $0.011\%$
\end{tabular}
\end{ruledtabular}
\end{table}

\begin{figure}[tbp]
\centering
\includegraphics[width=\textwidth]{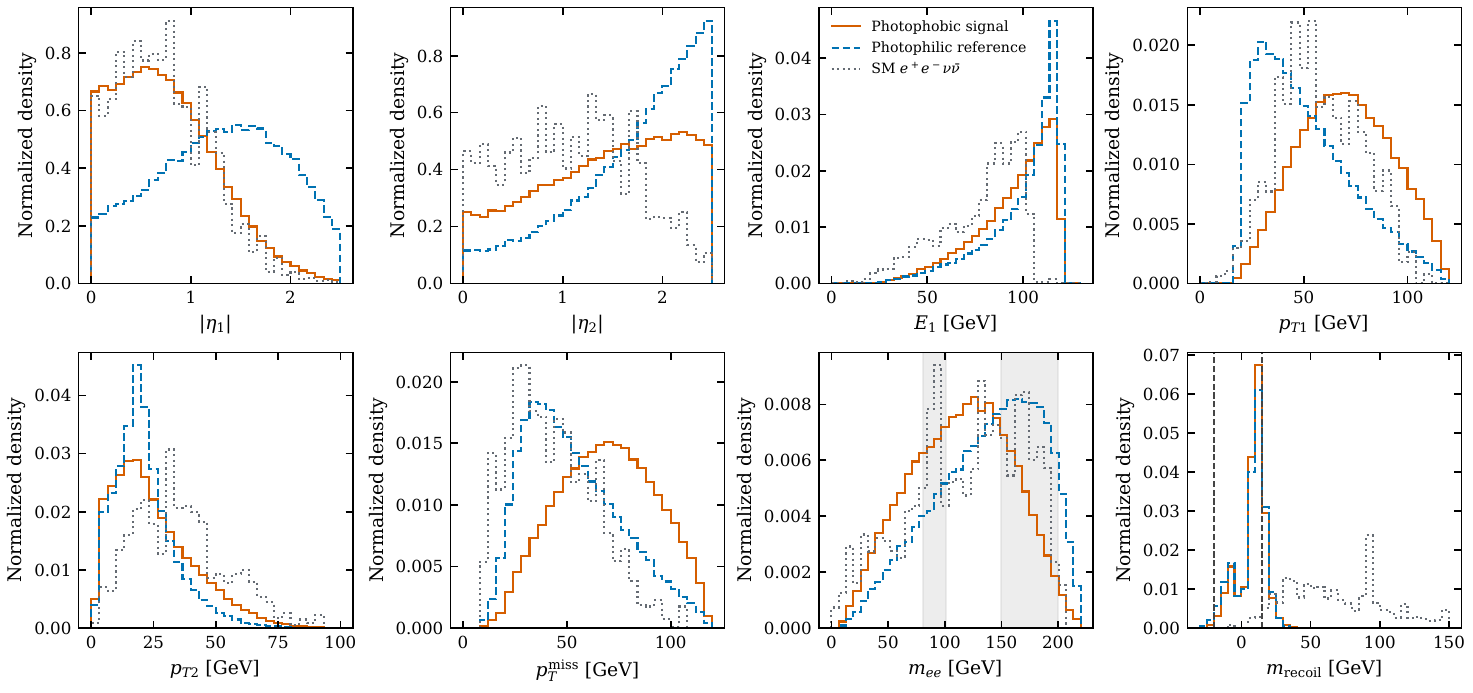}
\caption{Normalized distributions of reconstructed observables at $\sqrt{s}=240\GeV$ and $m_a=10\GeV$ for events passing baseline cuts plus $N_\gamma=0$, $\ptmiss>10\GeV$, and $|\cos\theta_{\rm miss}|<0.98$. Solid orange, dashed blue, and dotted gray curves denote the photophobic signal, photophilic background, and SM $e^+e^-\nu\bar\nu$ background, respectively. The gray bands on $m_{ee}$ mark the $Z$ and $W^+W^-$ veto windows, and the dashed lines on $m_{\rm recoil}$ denote the $[-20,15]\GeV$ selection window.}
\label{fig:kinematics}
\end{figure}

Figure~\ref{fig:kinematics} compares eight normalized kinematic distributions at $m_a=10\GeV$. In the angular panels, the photophobic signal peaks at smaller $|\eta_1|$, whereas the photophilic benchmark is skewed toward the forward acceptance boundary in both $|\eta_1|$ and $|\eta_2|$.

Complementary separation appears in the transverse variables: the photophobic benchmark yields harder $p_{T1}$ and $\ptmiss$ spectra than the photophilic benchmark, whereas the $E_1$ and $p_{T2}$ distributions overlap considerably. In the $m_{ee}$ and $m_{\rm recoil}$ panels, the SM $Z$-pole resonance, the $W^+W^-$ threshold peak, and the high-recoil $\nu\bar\nu$ tail are cleanly separated by the preselection windows marked by the gray bands and dashed lines. Because the SM $e^+e^-\nu\bar\nu$ distribution also overlaps both ALP benchmarks across individual one-dimensional projections even after all preselection cuts, we employ a multivariate classifier to exploit the multidimensional correlations among the electron angles, energies, and recoil momentum.

\subsection{Multivariate classification of the photophobic, photophilic, and SM events}
\label{sec:classification}

We train a three-class gradient-boosted decision tree using \textsc{XGBoost}~\cite{XGBoost} with balanced class weights across the photophobic, photophilic, and SM classes. The seven input features are
\begin{equation}
\bm x=\left(
|\eta_1|,|\eta_2|,E_1,p_{T1},p_{T2},
\frac{\eta_1}{\eta_2},\ptmiss
\right),
\label{eq:features}
\end{equation}
where the signed pseudorapidity ratio $\eta_1/\eta_2$ captures whether the two scattered electrons recoil into the same or opposite detector hemispheres. The classifier is trained at $m_a=10\GeV$ inside the preselection window using $38256$ photophobic, $30029$ photophilic, and $10664$ channel-weighted SM $e^+e^-\nu\bar\nu$ events split into training ($60\%$), validation ($20\%$), and test ($20\%$) sets with balanced class weights. Hyperparameter optimization on the validation set selects a maximum tree depth of $5$, with early stopping on the validation loss, and a learning rate of $0.03$.

For each event, the classifier assigns three class probabilities $(p_\SM,p_\philic,p_\phobic)$. We use $p_\phobic$ to quantify overall photophobic-versus-SM separation and $p_\SM$ to suppress residual SM $e^+e^-\nu\bar\nu$ contamination. To isolate the binary discrimination between the two ALP benchmarks independently of the SM class, we define the conditional score
\begin{equation}
r_\phobic=\frac{p_\phobic}{p_\phobic+p_\philic}.
\label{eq:conditional}
\end{equation}

\begin{figure}[tbp]
\centering
\includegraphics[width=.70\linewidth]{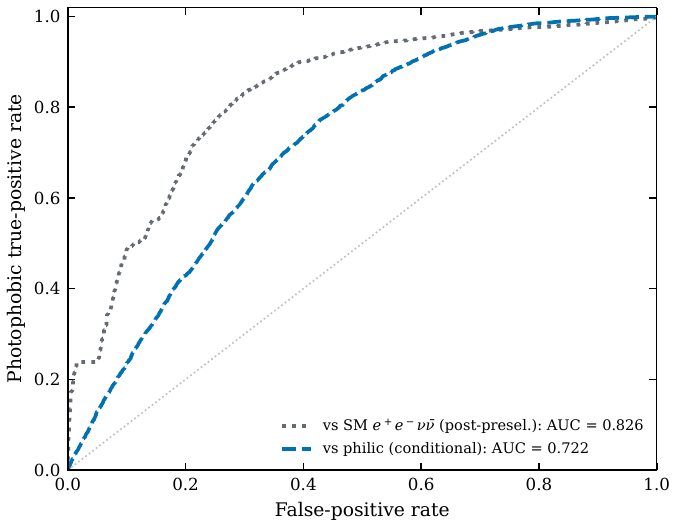}
\caption{Receiver operating characteristic (ROC) curves evaluated on the held-out $20\%$ test split inside the preselection window, taking the photophobic ALP as the positive class. The SM curve uses $p_\phobic$, while the conditional ALP comparison uses $r_\phobic$ defined in Eq.~\eqref{eq:conditional}.}
\label{fig:classifier}
\end{figure}

Figure~\ref{fig:classifier} shows the resulting receiver operating characteristic (ROC) curves. The area under the curve (AUC) reaches $0.826$ against the selected SM background and $0.722$ for the conditional comparison between the two ALP benchmarks. While the electroweak coupling structure leaves a clear imprint on the reconstructed electron kinematics, the photophilic background overlaps more closely with the signal than the SM background does, motivating a two-stage strategy: rejecting SM-like events with $p_\SM$ before profiling the full conditional-score distribution $r_\phobic$.

\subsection{SM-background suppression}
\label{sec:workingpoint}

Rather than applying a hard cut on $p_\phobic$, which discards events across the $r_\phobic$ spectrum that carry discriminating power in a shape fit, we retain the full conditional-score distribution $r_\phobic\in[0,1]$ after suppressing the SM $e^+e^-\nu\bar\nu$ background via an upper threshold $p_\SM<t_\SM$. For each component $j\in\{\phobic,\philic,\SM\}$, the post-preselection efficiency below $t_\SM$ is
\begin{equation}
\epsilon_j^{\rm post}(t_\SM)=\frac{1}{W_j}
\sum_{k\in j}w_k\,\Theta[t_\SM-p_\SM(\bm x_k)],
\qquad W_j=\sum_{k\in j}w_k,
\label{eq:psm-efficiency}
\end{equation}
where $w_k$ denotes the event cross-section weight inside the preselection window and $\Theta$ is the Heaviside step function.

To select $t_\SM$ objectively without tuning on the low-mass exclusion boundary, we maximize the SM-rejection counting significance on the held-out validation and test splits at the training mass $m_a=10\GeV$ and reference interaction scale $\Lambda_0=1\TeV$ ($\sigma_\phobic=1.050\,\mathrm{fb}$ before preselection) for $\Lumi=10.8\,\mathrm{ab}^{-1}$,
\begin{equation}
Z_\SM(t_\SM)=\frac{S(t_\SM)}{\sqrt{S(t_\SM)+B(t_\SM)}},
\label{eq:zsm-opt}
\end{equation}
where $S(t_\SM)$ and $B(t_\SM)$ denote the selected photophobic signal and SM $e^+e^-\nu\bar\nu$ yields passing $p_\SM<t_\SM$.

\begin{figure}[tbp]
\centering
\includegraphics[width=\textwidth]{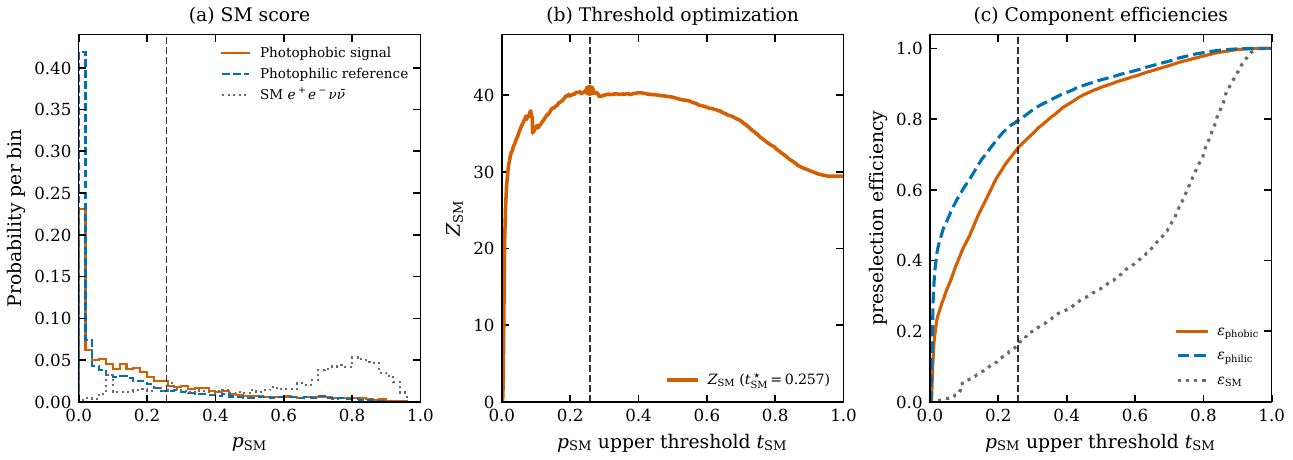}
\caption{Optimization of the SM-suppression threshold $p_\SM<t_\SM$ on the held-out validation and test splits at $m_a=10\GeV$, $\Lambda_0=1\TeV$, and $\Lumi=10.8\,\mathrm{ab}^{-1}$ inside the preselection window. (a) Normalized distributions of the SM class probability $p_\SM$ for each component. (b) SM-rejection counting significance $Z_\SM(t_\SM)$, peaking at $t_\SM^\star=0.257$. (c) Efficiencies $\epsilon_j^{\rm post}(t_\SM)$. The vertical dashed lines indicate the optimal working point $p_\SM<0.257$.}
\label{fig:threshold}
\end{figure}

Figure~\ref{fig:threshold} displays the $p_\SM$ score distributions, the threshold scan, and the corresponding efficiencies. Panel~(a) shows strong separation in $p_\SM$, with medians of $0.129$ for the photophobic signal, $0.043$ for the photophilic reference, and $0.704$ for the SM $e^+e^-\nu\bar\nu$ background. In panel~(b), scanning $t_\SM\in(0,1]$ in steps of $0.001$ yields a clear global maximum at
\begin{equation}
t_\SM^\star=0.257,\qquad Z_\SM(t_\SM^\star)=40.61,
\label{eq:workingpoint}
\end{equation}
improving markedly over the uncut preselection ($Z_\SM=29.42$ at $t_\SM=1.00$). As shown in panel~(c), at $p_\SM<0.257$ the efficiencies on the $10\GeV$ held-out sample are $71.84\%$ for the photophobic signal, $79.59\%$ for the photophilic reference, and $15.95\%$ ($0.257\,\mathrm{fb}$) for the SM $e^+e^-\nu\bar\nu$ background. To make full use of the simulated SM statistics for an unbiased ten-bin background template, five-fold out-of-fold validation yields a SM efficiency of $13.89\%$ ($0.224\,\mathrm{fb}$). Combining this working point with the preselection gives the total efficiencies summarized in Table~\ref{tab:mass-efficiencies}. Because the production kinematics depend only weakly on $m_a$ for $m_a\ll\sqrt{s}$, we apply the trained classifier and the cut $p_\SM<0.257$ directly across the mass scan in Sec.~\ref{sec:sensitivity}.

\begin{table}[tbp]
\caption{Combined selection efficiencies (sequential preselection plus $p_\SM<0.257$) at $m_a=10\GeV$, expressed relative to the generated cross sections. For the SM $e^+e^-\nu\bar\nu$ background, the efficiency from five-fold out-of-fold validation is $13.89\%$, giving a combined efficiency of $0.086\%$ ($0.224\,\mathrm{fb}$).}
\label{tab:mass-efficiencies}
\begin{ruledtabular}
\begin{tabular}{lc}
Component & Combined efficiency \\ \hline
Photophobic signal & $27.49\%$ \\
Photophilic background & $23.90\%$ \\
SM $e^+e^-\nu\bar\nu$ background & $0.086\%$
\end{tabular}
\end{ruledtabular}
\end{table}

\subsection{Invisible event yields and expected sensitivity}
\label{sec:sensitivity}

To contribute to the invisible final state, the produced ALP must traverse the detector before decaying. For an event $k$ with reconstructed ALP three-momentum $\bm p_{a,k}$, the laboratory-frame mean decay length and escape probability are
\begin{equation}
\ell_{a,k}=\frac{|\bm p_{a,k}|}{m_a}
\frac{\hbar c}{\Gamma_a(m_a,\Lambda)}, \qquad
\pout{}_k=\exp\left[-\frac{L_{\rm det}}{\ell_{a,k}}\right],
\label{eq:escape}
\end{equation}
where we take a fiducial detector radius $L_{\rm det}=4.5\,\mathrm m$. Reconstructing $\bm p_{a,k}$ from the outgoing electron four-momenta, we compute the sample-averaged escape probability over events with valid kinematics,
\begin{equation}
\langle\pout\rangle_j=
\frac{1}{N_j}\sum_{k=1}^{N_j}
\exp\left[-\frac{L_{\rm det}}{\ell_{a,k}}\right].
\label{eq:survival}
\end{equation}

For fixed Wilson coefficients, both the production cross sections and total decay widths scale with $\Lambda$ as
\begin{align}
\sigma_j(m_a,\Lambda)&=\sigma_j(m_a,\Lambda_0)
\left(\frac{\Lambda_0}{\Lambda}\right)^2,\nonumber\\
\Gamma_{a,j}(m_a,\Lambda)&=\Gamma_{a,j}(m_a,\Lambda_0)
\left(\frac{\Lambda_0}{\Lambda}\right)^2,
\label{eq:scaling}
\end{align}
with $\Lambda_0=1000\GeV$ and $j=\phobic,\philic$.

\begin{figure}[tbp]
\centering
\includegraphics[width=\textwidth]{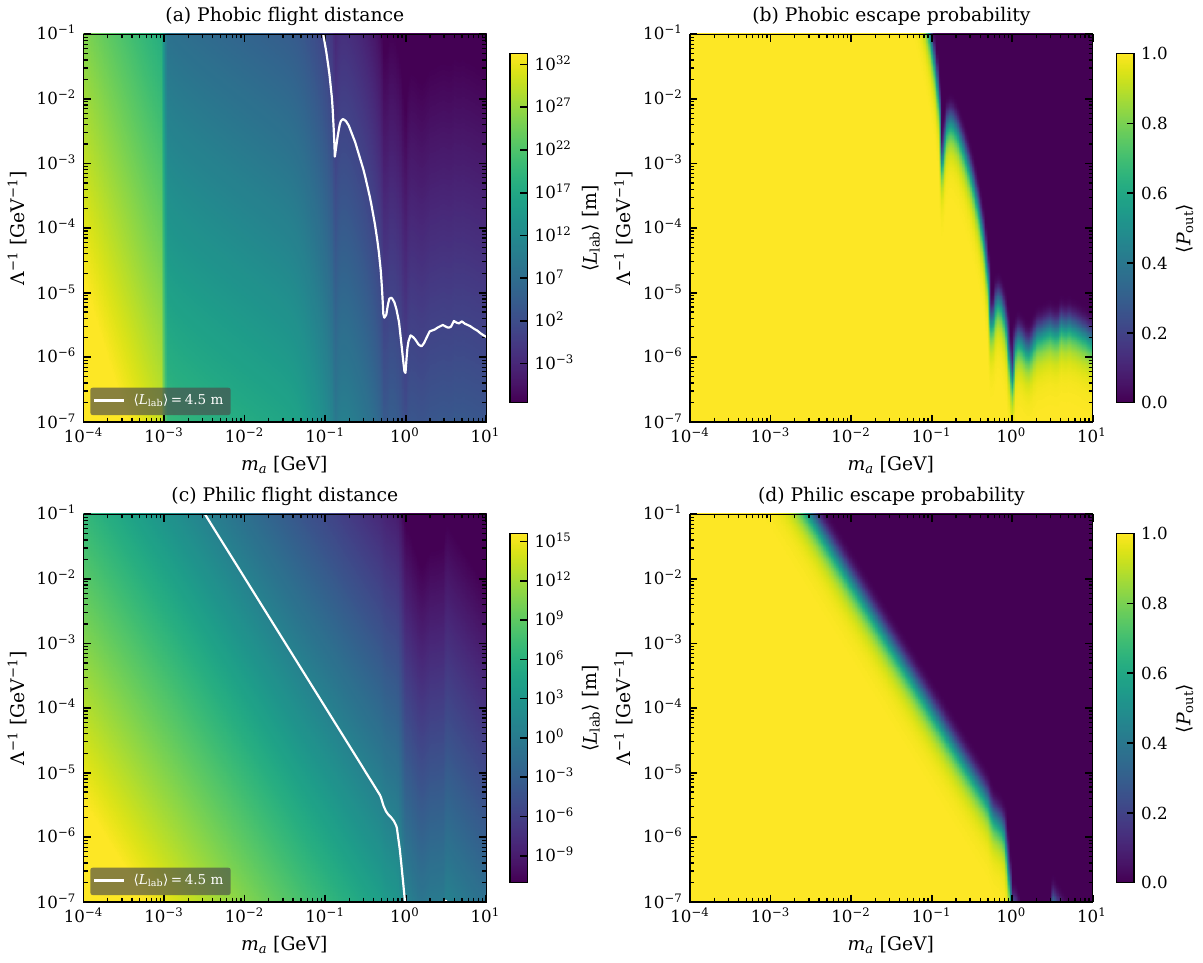}
\caption{Laboratory-frame mean flight distances (left, with white contours at $L_{\rm det}=4.5\,\mathrm m$) and event-averaged escape probabilities $\langle\pout\rangle$ (right) for the photophobic (top) and photophilic (bottom) benchmarks.}
\label{fig:lifetime}
\end{figure}

Figure~\ref{fig:lifetime} illustrates the interplay between production and decay across the $(m_a,\Lambda^{-1})$ plane. Larger couplings $\Lambda^{-1}$ increase the production rate but shorten the decay length $\ell_a$, suppressing the escape probability at higher masses. Away from narrow hadronic resonances at low masses, the tree-level diphoton channel renders the photophilic ALP substantially shorter-lived than the photophobic ALP at the same $(m_a,\Lambda)$, further depleting the photophilic invisible background once lifetime effects are included.

Combining production cross sections with event-by-event escape
probabilities, we estimate how often a photophobic signal allows us
to reject the photophilic hypothesis at a given mass. The projection
assumes the combined four-interaction-point luminosity
$\Lumi=10.8\,\mathrm{ab}^{-1}$ at $\sqrt{s}=240\GeV$ from the FCC-ee
feasibility study~\cite{FCC:2025FS}, together with a residual Standard Model (SM)
background cross section of $0.224\,\mathrm{fb}$ after preselection and $p_\SM<0.257$ selection.

The range $[0,1]$ of the conditional score $r_\phobic$ in
Eq.~\eqref{eq:conditional} is divided into ten equal-width bins.
Template distributions are built from events passing the event selection defined above.

Across a logarithmically spaced grid of $150$ ALP masses in $10^{-4}\GeV\leq m_a\leq 10\GeV$, the signal yield $s_{Hi}$ in bin $i$ is obtained by summing the escape probabilities of selected events in that bin, evaluated via Eq.~\eqref{eq:escape} using the ALP momentum and benchmark width. This sum is normalized to all signal events generated at that mass and scaled by the production cross section and integrated luminosity.

Both hypotheses share the same SM expectation $b_i$, which sums to
$2419.2$ events across the ten bins. Given bin counts $n_i$, the
likelihood is
\begin{equation}
	\mathcal L_H=\prod_{i=1}^{10}\operatorname{Pois}(n_i\mid b_i+s_{Hi}),
	\label{eq:model-likelihood}
\end{equation}
where $H=P,F$ denote the photophobic and photophilic
benchmarks, respectively.

At fixed $m_a$, we treat the photophilic hypothesis as the null and
fit the observed or pseudo-data bin counts under both hypotheses,
varying $\Lambda_P^{-1}$ and $\Lambda_F^{-1}$ independently. Bin yields
are interpolated linearly in $\Lambda^{-1}$ between template points,
including a zero-coupling template, and compared via the test
statistic
\begin{equation}
	T=2\ln\frac{\mathcal L_P^{\max}}{\mathcal L_F^{\max}},
	\label{eq:model-test-statistic}
\end{equation}
so larger values of $T$ favor a photophobic signal.

Across the photophilic coupling scan, we generate Poisson
pseudoexperiments and refit both models to each sample. Taking the
biggest $31.73\%$, $5\%$, and $0.27\%$ of $T$ values gives a conservative tail estimate at
each coupling, and the largest of these estimates across the scan sets
the rejection threshold $c_F(m_a)$ at mass $m_a$. We reject the
photophilic hypothesis when $T>c_F(m_a)$, targeting a false-rejection
rate of at most $31.73\%$, $5\%$, and $0.27\%$ across the calibrated couplings.

\begin{figure}[!htbp]
	\centering
	\includegraphics[width=.62\linewidth]{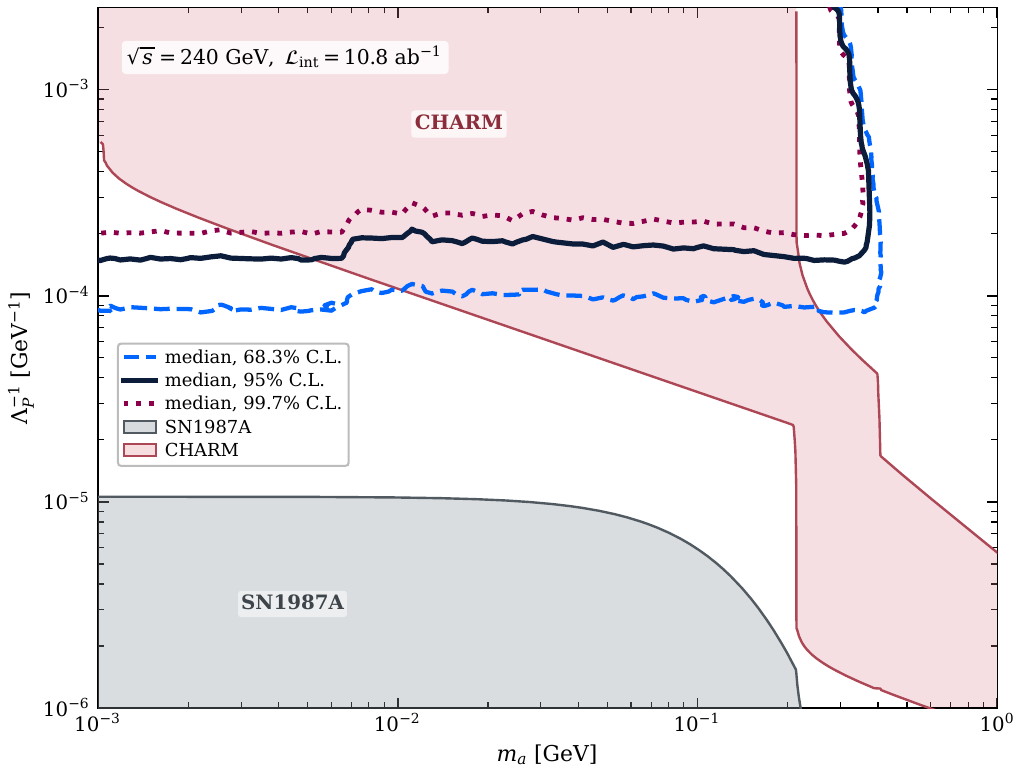}
	\caption{Median expected exclusion contours ($50\%$ rejection power) of the
photophilic benchmark for a photophobic signal at $\sqrt{s}=240\GeV$ and
$\Lumi=10.8\,\mathrm{ab}^{-1}$, shown as unfilled curves at nominal
$68.3\%$ (dashed, $1\sigma$), $95\%$ (solid, $2\sigma$), and $99.7\%$
(dotted, $3\sigma$) C.L.\ against the true photophobic coupling
$\Lambda_P^{-1}$, with the photophilic coupling fitted independently at each
mass. For reference, shaded regions display existing exclusion bounds on the photophobic benchmark from SN1987A cooling and the
CHARM beam-dump search.}
	\label{fig:sensitivity}
\end{figure}

At each mass and coupling in the photophobic scan, independent
pseudoexperiments are drawn from the corresponding bin yields, and the
rejection fraction defines the exclusion power.
Figure~\ref{fig:sensitivity} shows the contour where this fraction
reaches $50\%$, corresponding to the median expected exclusion at a
nominal $68.3\%$, $95\%$, and $99.7\%$ CL.

Near $m_a\simeq 1.02\,\mathrm{MeV}$, the median contours reach
$\Lambda_P^{-1}\simeq 8.47\times10^{-5}\GeV^{-1}$ ($68.3\%$~C.L.),
$1.48\times10^{-4}\GeV^{-1}$ ($95\%$~C.L.), and
$2.01\times10^{-4}\GeV^{-1}$ ($99.7\%$~C.L.), while the highest sampled
masses achieving at least $50\%$ rejection power are $m_a\simeq 0.390$,
$0.361$, and $0.334\GeV$, respectively. The step around $7$--$8\,\mathrm{MeV}$
arises from a competitive photophilic fit at large coupling and short
lifetime, where prompt decays inside the detector reduce the escaping signal
yield near the upper mass edge.

For context, Fig.~\ref{fig:sensitivity} also overlays SN1987A and CHARM~\cite{Craig:2018} constraints on the photophobic benchmark. We note that
these shaded regions represent single-hypothesis ALP-versus-SM discovery or
exclusion limits, whereas our VBF contours
quantify the kinematic discrimination between the photophobic and photophilic
coupling alignments assuming an invisible ALP is produced. The VBF contours extend beyond the CHARM and SN1987A bounds.

\section{Summary}
\label{sec:summary}

We have studied the discrimination of ALP electroweak couplings through the kinematics of the accompanying electrons in $e^+e^-\to e^+e^-a$ at FCC-ee ($\sqrt{s}=240\GeV$). Comparing the photophobic ($C_{BB}=-C_{WW}$) and photophilic ($C_{BB}=C_{WW}$) benchmarks within the same pseudoscalar operator basis, the absence of tree-level $\gamma\gamma$ fusion in the photophobic case eliminates the doubly collinear photon enhancement and leaves neutral-fusion diagrams mediated by at least one massive $Z$ boson. This shifts the outgoing electrons toward more central pseudorapidities and harder transverse momenta.

To suppress the SM $e^+e^-\to e^+e^-\nu\bar\nu$, $e^+e^-\to e^+e^-\gamma$, and $e^+e^-\to\tau^+\tau^-$ backgrounds, we impose sequential physics preselection cuts: $N_\gamma=0$, $\ptmiss>10\GeV$, $|\cos\theta_{\rm miss}|<0.98$, $Z$ and $W^+W^-$ mass vetoes, and $-20\GeV<m_{\rm recoil}<15\GeV$. A three-class \textsc{XGBoost} classifier trained on seven reconstructed electron and recoil observables at $m_a=10\GeV$ inside this preselection window achieves an AUC of $0.826$ against the SM $e^+e^-\nu\bar\nu$ background and a conditional AUC of $0.722$ between the photophobic and photophilic ALP benchmarks. Optimizing the selection threshold yields a working point $p_\SM<0.257$ whose combined preselection and \textsc{XGBoost} selection efficiencies give $27.49\%$ for the photophobic signal and $23.90\%$ for the photophilic background.

Using the full ten-bin conditional-score ($r_\phobic$) distribution at $\Lumi=10.8\,\mathrm{ab}^{-1}$, the median expected exclusion contour at $95\%$ CL in Fig.~\ref{fig:sensitivity} reaches a highest sampled mass of $m_a\simeq0.361\GeV$. Near $m_a=\ProfiledBoundaryMassMeV\,\mathrm{MeV}$, the contour reaches $\Lambda^{-1}_P\simeq1.48\times10^{-4}\,\mathrm{GeV}^{-1}$. Extending electron tagging to smaller polar angles or performing a continuous likelihood fit in the $(C_{WW},C_{BB})$ plane could further sharpen sensitivity to the electroweak couplings of long-lived ALPs at future lepton colliders.

\begin{acknowledgments}
This work is supported by the National Natural Science Foundation of China (NSFC)
under Grant Nos. 12675143 and 12275367, the Fundamental Research Funds for the Central Universities,
and the Sun Yat-Sen University Science Foundation.
\end{acknowledgments}

\bibliographystyle{apsrev4-2}
\bibliography{references}
\end{document}